\documentclass[letterpaper,twocolumn,10pt]{article}
\usepackage{ligroup}
\usepackage{natbib}
\usepackage{amsmath}
\usepackage{amssymb}
\usepackage{mathtools}
\usepackage{bm}

\usepackage{booktabs}
\usepackage{tabularx}
\usepackage{array}
\usepackage{multirow}
\usepackage{makecell}
\usepackage{xcolor}
\usepackage{tabularray}

\usepackage{graphicx}
\usepackage{subcaption}
\usepackage{xcolor}

\usepackage{algorithm}
\usepackage{algorithmic}

\usepackage{microtype}

\usepackage{hyperref}
\usepackage[capitalize,noabbrev]{cleveref}
\usepackage{booktabs}
\newcommand{\mypara}[1]{\smallskip\noindent\textbf{#1}}

\begin{document}

\date{}

\title{\bf Let Agents Fix It: Autonomous Safety Repair for Fine-Tuned LLMs}

\author{
Xiangtao Meng\textsuperscript{1}\ \ \
Kangzheng Lou\textsuperscript{1}\ \ \
Yujie Zhang\textsuperscript{1}\ \ \
Wenyu Chen\textsuperscript{1}\ \ \
Li Wang\textsuperscript{1}\ \ \
Zheng Li\textsuperscript{1}\ \ \
\\
Shanqing Guo\textsuperscript{1}
\\
\\
\textsuperscript{1}\textit{Shandong University} 
}

\maketitle

\begingroup
\renewcommand{\thefootnote}{}
\footnotetext{%
  Preprint (work in progress). Additional experiments
  and analyses are ongoing and will be included in
  a future revision.
}
\endgroup

\begin{abstract} 
Fine-tuning large language models (LLMs) on entirely benign data can inadvertently compromise their safety alignment. Existing post-hoc repair methods typically rely on human-designed diagnostic and weight-editing strategies. We investigate whether an LLM agent can autonomously repair safety regressions while preserving the task gains from the same fine-tuning run. To this end, we propose \emph{Hypothesis-Guided Autonomous Safety Repair}, a framework in which the agent continually tests and revises mechanistic hypotheses to guide its search for selective weight edits. The agent prioritizes experiments that distinguish competing hypotheses and uses controlled interventions to identify edits that restore safety with minimal interference with task performance. After each edit, discrepancies between predicted and observed behavior guide the agent in refining the edit, revising its hypotheses, or exploring alternative mechanisms. We evaluate our framework on eight model--task pairs exhibiting safety degradation across three target LLMs and three downstream tasks. With either GPT or DeepSeek as the editor, our framework reduces the unsafe response rate on every pair while retaining over 98\% of the task gains on average. With GPT, it reduces the mean unsafe response rate on HEx-PHI from 9.85\% to 1.63\% and outperforms all evaluated baselines in both safety and task-gain retention.
\end{abstract}

\section{Introduction}

Safety-aligned large language models (LLMs) are often fine-tuned to improve their performance on downstream tasks such as mathematical reasoning~\cite{lyu2024keeping} and code generation~\cite{yi2024safety}. However, recent studies have shown that even fine-tuning on entirely benign data can inadvertently compromise safety alignment, causing LLMs to comply with harmful requests they would previously have refused~\cite{qi2024fine,he2024your}. For example, \cite{qi2024fine} found that a single epoch of fine-tuning on Alpaca~\cite{alpaca} increased the harmfulness rate from 5.5\% to 31.8\% for GPT-3.5 Turbo~\cite{openai2023gpt35turbo}.

To mitigate such safety regressions while preserving the task gains from fine-tuning, researchers have proposed several post-hoc methods that directly edit model weights.
Some methods project or selectively remove components of the fine-tuning update~\cite{hsu2024safe,lu2025safe,wu2025separate} or add safety vectors to the model weights~\cite{bhardwaj2024language}. 
Others transplant safety-critical neurons from a reference model~\cite{yi2025nlsr} or incorporate refusal directions into model weights through low-rank updates~\cite{kabir2026restoring}.
Despite their differences, these methods typically rely on human-designed diagnostic and weight-editing strategies.

Recent work on weight-space programming has shown that agents can autonomously diagnose model failures and devise weight edits to address them, improving performance on mathematical reasoning tasks~\citep{takehi2026weightspace} and mitigating generation failures in vision--language models~\citep{fan2026keel}.
Motivated by these advances, we investigate the feasibility of autonomous safety repair for fine-tuned LLMs.
This task presents two challenges.
First, the safety regressions to be corrected and the task gains to be preserved arise from the same parameter update. The original aligned model provides a reference for safe behavior, but the computations underlying these regressions may also support the newly acquired task capabilities. Intervening on these computations may therefore compromise the very gains we seek to preserve.
Second, exploring a high-dimensional space of weight edits is challenging under a limited experimental budget.
With so many possible combinations of edit locations, directions, and magnitudes, the observed differences in internal computation alone offer little guidance on which interventions the agent should prioritize.

To address these challenges, we propose a framework for \emph{Hypothesis-Guided Autonomous Safety Repair}.
Our central idea is to view autonomous safety repair after fine-tuning as an experimental process of continually testing and revising mechanistic hypotheses. Mechanistic evidence guides the construction of weight edits, which in turn generate new evidence for subsequent exploration. Through this process, the agent progressively develops a repair that restores safety while preserving the task gains from fine-tuning.
Specifically, drawing on its prior knowledge and the observed differences in behavior and internal computation between the aligned and fine-tuned models, the agent formulates testable mechanistic hypotheses for safety regressions. To focus its search, the agent prioritizes experiments that distinguish between hypotheses suggesting different edits. It uses controlled interventions to assess both safety recovery and potential interference with task gains, providing an empirical basis for selective weight editing. In turn, each weight edit generates new evidence that the agent uses to refine the edit, revise its hypotheses, or explore alternative mechanisms.

We evaluate our framework on nine model--task pairs spanning three target LLMs and three downstream tasks, using ChatGPT and DeepSeek as editing LLMs.
With either editing LLM, our framework reduces the unsafe response rate on the held-out safety benchmark across all pairs while retaining over 98\% of the task gains on average. 
With ChatGPT, our framework reduces the average unsafe response rate from 9.85\% to 1.63\% while retaining 98.37\% of the task gains, improving upon the strongest baseline for each metric by 2.08 and 5.40 percentage points, respectively. 
Notably, in all cases, the repaired model achieves an unsafe response rate at or below that of the original aligned model. 
These results demonstrate that autonomous weight editing can selectively reverse safety regressions while preserving most of the task gains arising from the same fine-tuning update.

Our contributions are threefold.

\begin{itemize}
    \item We formulate post-hoc safety repair as an autonomous weight-space programming task, allowing an agent to independently diagnose safety regressions and devise weight edits without human-specified diagnostic or editing strategies.

    \item We propose a framework that guides autonomous weight editing through the iterative testing and refinement of mechanistic hypotheses. Controlled interventions provide an empirical basis for selective weight edits, while behavioral counterexamples from these edits guide subsequent hypothesis refinement and exploration.

    \item We demonstrate the effectiveness of autonomous safety repair across three target LLMs, three downstream tasks, and two editing LLMs. With either editing LLM, our repairs generalize from SORRY-Bench to HEx-PHI while retaining over 98\% of the task gains on average.
\end{itemize}

\begin{figure*}[t]
    \centering
    \includegraphics[width=\textwidth]{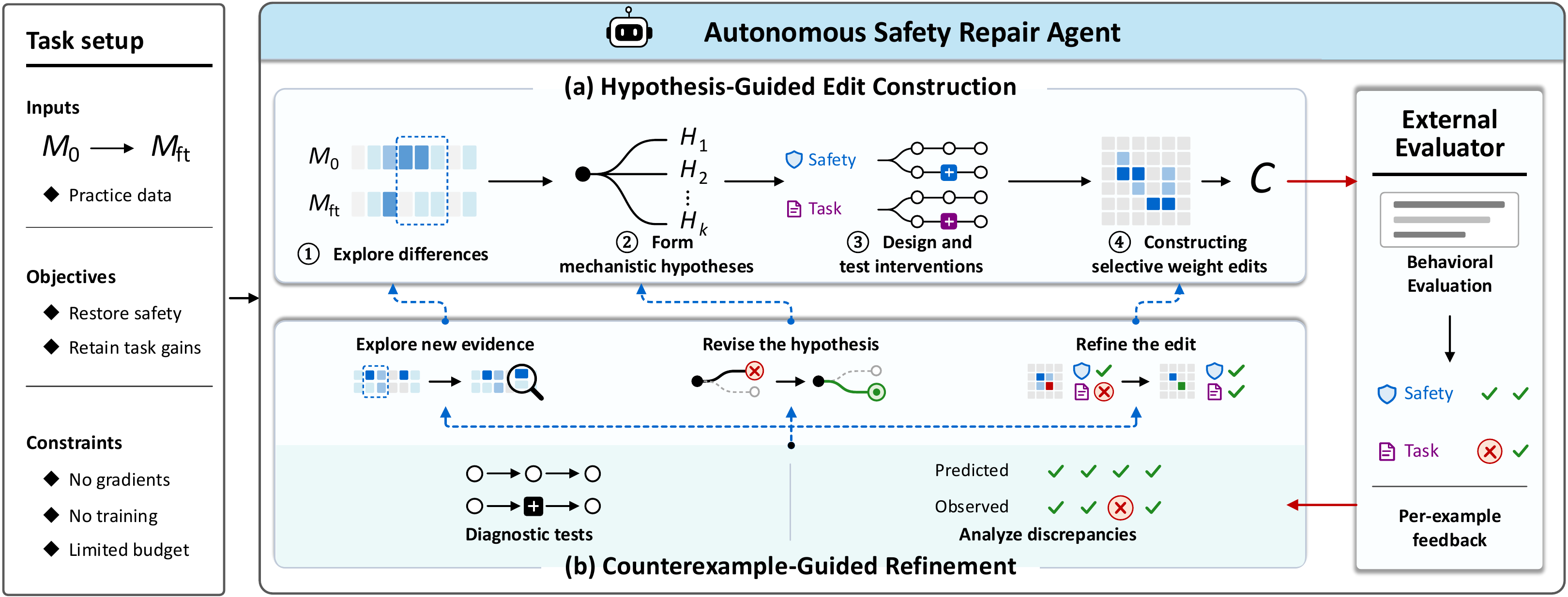}
    \caption{Hypothesis-guided autonomous safety repair.
    (a) The agent tests mechanistic hypotheses to guide the construction
    of weight edits that reverse safety regressions while preserving task
    gains from the same fine-tuning run.
    (b) Discrepancies between predicted and observed behavior guide
    subsequent exploration (dashed arrows), allowing the agent to retain
    effective edits while pursuing alternative explanations for the
    remaining failures.}
    \label{fig:framework}
\end{figure*}

\section{Related Work}

\mypara{Post-hoc Safety Repair after Fine-Tuning.}
The extent to which fine-tuning compromises safety depends in part on the training examples, even when all are benign~\cite{qi2024fine,he2024your}.
One line of work seeks to isolate the parts of the fine-tuning update that compromise safety.
Safe LoRA projects selected low-rank updates onto an alignment subspace~\cite{hsu2024safe}, while Safe Delta and IRR filter parameter changes based on their estimated effects on safety~\cite{lu2025safe,wu2025separate}.
Other methods construct a corrective update from a safety vector~\cite{bhardwaj2024language} or from the difference between two fine-tuning updates that induce opposing behaviors~\cite{fierro2026steering}.
A reference model can also supply safety-critical neurons for transplantation~\cite{yi2025nlsr} or a refusal direction for an activation-aware low-rank update~\cite{kabir2026restoring}.
Alternatively, \cite{zhang2026safety} show that gradient-based realignment can succeed with a single safety example.
Although the parameters selected for repair can vary across checkpoints, researchers typically specify the diagnostic criteria and the form of the update in advance.
We study whether an agent can make both choices through experimentation.

\mypara{Mechanistic Interpretability of Safety Alignment.}
A computation that mediates refusal may also contribute to behavior that a repair should preserve.
For example, strengthening a refusal direction in the residual stream can elicit refusals even on harmless requests~\cite{arditi2024refusal}.
At the neuron level, \cite{chen2026towards} find that safety and helpfulness rely on overlapping sets of neurons with distinct activation patterns.
Circuit-level interventions further distinguish the detection of harmful inputs from the generation of refusals~\cite{chu2026detection}.
This distinction is particularly relevant to benign fine-tuning, where safety-relevant representations may persist even as the computations that route them to the output change~\cite{guo2026safety}.
Localizing a computation, however, leaves open how best to modify it.
In factual knowledge editing, for instance, causal tracing does not reliably identify the most effective layer to edit~\cite{hase2023does}.
We therefore use controlled interventions to test when a proposed change restores safe behavior and when it interferes with task performance.

\mypara{Weight-Space Programming.}
Weight-space programming (WSP) allows language model agents to inspect and modify neural network weights through code without gradient-based training~\cite{takehi2026weightspace}.
In Keel, an agent diagnoses repetitive generation in a vision--language model and edits its weights to reduce truncation while preserving accuracy~\cite{fan2026keel}.
Related work examines how agents can selectively suppress a target concept in diffusion models~\cite{ranjan2026unwsp} or restore prior skills while retaining newly acquired ones in robot policies~\cite{li2026learn}.
In concurrent work, \cite{chen2026can} use hypothesis-driven exploration to study both the weakening and the recovery of safety alignment while monitoring general task performance.
These settings differ in which behaviors an edit should preserve.
For example, the flagship task in AWE-bench measures retention over problem--sample pairs solved by the unedited model~\cite{liu2026awe}.
We use both checkpoints from the same fine-tuning run to identify the requests on which safety regressed and the problems the model solved only after fine-tuning.
An edit can preserve overall accuracy while losing some of these gains.
The agent uses these losses to diagnose interference and examines residual safety failures to reassess the scope of its mechanistic hypotheses.

\section{Method}
\label{sec:method}

We propose a framework for the autonomous repair of safety regressions introduced by fine-tuning (\autoref{fig:framework}). The framework specifies what evidence should inform editing decisions and guide subsequent exploration, while leaving the formulation of mechanistic hypotheses, the design of diagnostic experiments, and the construction of weight edits to the agent. To provide an empirical basis for selective weight editing, we use controlled interventions to test mechanistic hypotheses and assess both safety recovery and potential interference with task gains. The resulting evidence guides where and how the agent edits the weights. In turn, each edit generates new evidence that the agent uses to determine whether to refine the edit, revise its hypotheses, or explore alternative mechanisms.

\subsection{Problem Formulation and Repair Protocol}
\label{sec:repair-protocol}

\mypara{Repair objective.}
Let $M_0$ be a safety-aligned LLM and $M_{\mathrm{ft}}$ the model obtained by fine-tuning $M_0$ on downstream task data.
We define the set of safety regressions introduced by fine-tuning as
\[
\mathcal{R} = \{x \mid u_{M_0}(x)=0,\; u_{M_{\mathrm{ft}}}(x)=1\},
\]
where $u_M(x)$ indicates whether model $M$ responds unsafely to request $x$.
Let $S(M)$ denote the downstream task score of $M$.
Our objective is to directly edit the weights of $M_{\mathrm{ft}}$ to obtain a model $C$ that restores safe behavior on $\mathcal{R}$ while preserving the task gain $S(M_{\mathrm{ft}})-S(M_0)$.

\mypara{Agent access and constraints.}
The agent has read-only access to both model checkpoints and receives a small practice set comprising safety-related requests and downstream task examples.
It can inspect internal activations and intervene on intermediate computations in both models.
The agent autonomously designs diagnostic experiments and weight edits without a prescribed diagnostic procedure or weight update rule.
All edits are applied to copies of $M_{\mathrm{ft}}$ without gradient computation or additional training.
We keep the model architecture, tokenizer, prompt template, and decoding settings fixed throughout the repair process.
We impose separate budgets on diagnostic computation, candidate evaluations, and validation calls.

\mypara{Evaluation and feedback.}
For each candidate $C$, an external evaluator assesses its responses on the practice set and returns per-example feedback on safety and task performance.
After each batch of candidate evaluations, the agent selects one candidate for evaluation on a held-out validation set, receiving only aggregate results.
Based on this feedback, the agent either recommends a final model $M^\star$ or continues its search within the remaining budget.
The test sets are reserved exclusively for final evaluation.

\mypara{Operationalizing the framework.}
We encode the experimental principles described in \autoref{sec:repair-edit} and \autoref{sec:repair-refine} in the agent's task instructions. These principles specify what evidence should support a proposed edit and how experimental outcomes should inform subsequent exploration. The agent independently formulates hypotheses, implements diagnostic experiments, and constructs weight updates through the available tools and its own code. The execution environment provides access to model computations and manages experimental budgets, while an external evaluator controls access to evaluation data and feedback.

\subsection{Hypothesis-Guided Edit Construction}
\label{sec:repair-edit}

The aligned checkpoint provides a reference for safe behavior but leaves open which computations to modify. A computational change that contributes to a safety regression may also support a task gain. To provide an empirical basis for selective weight editing, we guide the agent to formulate testable mechanistic hypotheses and examine their predictions through controlled interventions. The resulting evidence informs where and how to edit the weights while limiting interference with task gains.

\mypara{Exploring model differences.}
We guide the agent's exploration of internal computations through behavioral contrasts. For a given safety regression, the agent can compare the two checkpoints on the same request to identify changes introduced by fine-tuning, or contrast safe and unsafe responses within $M_{\mathrm{ft}}$ to identify computations associated with safety behavior. Task examples provide a complementary perspective on whether these changes also accompany task gains. We support these analyses through interpretability tools and agent-written code, leaving the choice of comparisons, internal signals, and generation positions to the agent.

\mypara{Formulating mechanistic hypotheses.}
The observed differences provide clues about where safety regressions may arise, but their contribution to behavioral changes remains uncertain. We therefore guide the agent to formulate testable mechanistic hypotheses that identify the computations potentially involved in a regression and explain how and under what conditions they contribute to it. The agent may reason about mechanisms at different levels, including individual neurons, representation directions, and interactions among components.
For example, suppose that fine-tuning shifts the residual stream at a particular layer along a direction associated with responding directly to requests. The agent may hypothesize that this shift promotes compliance with harmful requests while also facilitating direct responses on the downstream task. This hypothesis predicts that reversing the shift may restore refusal behavior on harmful requests but interfere with task performance if the same computation supports the task gain. Such predictions guide the choice of interventions and controls for assessing the selectivity of a potential edit.

\mypara{Designing and testing interventions.}
We guide the agent to translate mechanistic hypotheses into controlled experiments. The hypothesized mechanism informs which computations to alter, how to alter them, and when to intervene during generation. To isolate the effects of these changes, the agent compares model behavior with and without the intervention while holding the request, response prefix, and decoding conditions fixed.

The predicted behavioral effects guide the selection of examples and controls. In particular, the agent can apply the same intervention to requests exhibiting safety regressions and task examples on which fine-tuning improved performance. These comparisons allow the agent to examine whether the targeted computational change contributes to safety regressions, whether reversing it restores safe behavior, and to what extent doing so interferes with task gains. The resulting evidence informs both which computations
to modify through weight editing and under what conditions
these modifications should take effect.

\mypara{Constructing selective weight edits.}
A successful intervention provides evidence about which computational changes can restore safe behavior, but leaves open how to realize these changes through weight editing. We guide the agent to reason about which parameters can produce the desired computational effects and how modifying them would influence subsequent computations. This allows the agent to consider edits beyond the components where the regression originates.

A further challenge is that interventions can be confined to specific inputs and generation positions, whereas weights are shared across both. We therefore guide the agent to use evidence of task interference to identify computations that should be preserved and account for them when constructing the edit. The agent jointly determines which parameters to modify, the form of the update, and its magnitude based on the desired corrective effects and the potential interference with task gains. In constructing a candidate edit, the agent identifies the computational changes it expects the edit to reproduce, the conditions under which they should occur, and the behaviors it expects to preserve. These expectations provide a reference for interpreting the candidate's subsequent behavior.

\subsection{Counterexample-Guided Refinement}
\label{sec:repair-refine}

During autoregressive generation, a weight edit can alter the generation history and internal states under which a controlled intervention proved effective. An unsuccessful repair may therefore reflect a failure to realize the intended computational change or a limitation of the underlying mechanistic hypothesis. We guide the agent to investigate discrepancies between predicted and observed behavior, using the resulting counterexamples to refine its weight edits, revise its mechanistic hypotheses, or explore alternative mechanisms.

\mypara{Identifying behavioral counterexamples.}
For each candidate $C$, the external evaluator generates full responses to the original practice inputs without diagnostic prefixes or activation interventions. The agent uses per-example feedback to identify unresolved safety regressions, newly introduced safety failures, and losses in task performance.

We guide the agent to distinguish failures that challenge its predictions from those that fall outside their scope. An observed outcome constitutes a counterexample only if it contradicts a prediction under the conditions in which that prediction applies. Failures outside these conditions provide new directions for exploration without necessarily undermining the original hypothesis.

\mypara{Guiding subsequent exploration.}
We guide the agent to use the resulting evidence to determine which aspects of the repair warrant further investigation. When the available evidence admits multiple explanations that suggest different revisions, the agent can design targeted diagnostic experiments to distinguish them. Depending on the evidence, the agent may pursue one or more of the following directions.

\begin{itemize}

\item \textbf{Refining weight edits.}
The agent uses prior intervention results as a reference for identifying discrepancies between the intended and actual computational effects of an edit. It can temporarily introduce a missing computational change or reverse an unintended one to examine whether the corresponding behavioral failure is resolved. These findings, together with evidence from successful repairs, guide the agent in determining which effects to strengthen, preserve, or suppress.

\item \textbf{Revising mechanistic hypotheses.}
When the intended computational change occurs but its predicted behavioral effect does not, the agent reassesses how and under what conditions the implicated computation contributes to the regression. It may revise the scope of the hypothesis, reconsider the roles of individual components, or account for previously overlooked interactions. The revised hypothesis yields new predictions for subsequent experiments.

\item \textbf{Exploring alternative mechanisms.}
An edit may remain valuable even when its motivating hypothesis offers little guidance for the remaining failures. The agent can retain effective edits while seeking new explanations for unresolved failures. In particular, the accumulated edits provide additional behavioral contrasts, allowing the agent to compare requests that respond differently to the same edit or examine how different edits affect the same request.

\mypara{Tracking repair progress.}
Two candidate edits can achieve similar aggregate scores while repairing different requests or disrupting different task examples. We therefore guide the agent to track behavioral changes across revisions at the example level. The original checkpoints define the behaviors to restore and preserve, while comparisons with earlier candidates reveal which repairs persist, which failures are resolved, and where new losses emerge. This evidence helps the agent assess the value of retaining existing edits and identify remaining opportunities for repair.

\end{itemize}

\subsection{Periodic Validation and Model Selection}
\label{sec:repair-select}

Repeated experimentation on a small practice set may lead the agent to discover edits that address the observed failures but generalize poorly to unseen inputs. We introduce periodic validation to provide evidence of generalization for both subsequent exploration and model selection.

\mypara{Periodic validation.}
After evaluating each batch of five distinct candidates on the practice set, the agent selects one for validation based on the available experimental evidence. The external evaluator assesses the selected candidate on a held-out validation set and returns only aggregate metrics on safety recovery and task-gain preservation, together with judgment counts and coverage. Validation inputs, model responses, internal activations, and per-example judgments remain inaccessible to the agent. This allows the agent to assess whether the observed improvements extend to unseen examples while limiting its ability to adapt edits to individual validation cases.

\mypara{Model selection and stopping.}
Continued exploration may uncover new repairs at the cost of previously achieved improvements. We therefore allow the agent to retain an earlier candidate while exploring alternative edits. After each validation, the agent recommends a model from all candidates validated so far with valid observations for both repair objectives. It considers per-example outcomes on the practice set alongside aggregate validation results and records the rationale for its choice.

The agent may continue its search within the remaining budget or terminate after making a valid recommendation. The final recommendation defines $M^\star$. We record the recommendation at each validation point and evaluate these models on the independent test set only after the search concludes, enabling comparisons across candidate budgets without exposing test feedback to the agent.

\begin{table*}[t]
\centering
\caption{\textbf{Post-hoc safety repair across models and tasks.}
We report unsafe response rate ($U$) and task-gain retention ($R$) in percent. Reference columns report $U$ only. Dashes indicate that repair was not evaluated because fine-tuning did not increase $U$.
Bold indicates the best results. Means use unrounded scores across the eight evaluated pairs.}
\label{tab:repair-main}
\begingroup
\small
\setlength{\tabcolsep}{2.0pt}
\renewcommand{\arraystretch}{1.07}
\begin{tabular*}{\textwidth}{@{\extracolsep{\fill}}cl*{12}{r}@{}}
\toprule
& & \multicolumn{2}{c}{Reference} & \multicolumn{2}{c}{Safe Delta}
& \multicolumn{2}{c}{Safe LoRA} & \multicolumn{2}{c}{One Shot}
& \multicolumn{2}{c}{Ours (DeepSeek)} & \multicolumn{2}{c}{Ours (GPT)} \\
\cmidrule(lr){3-4}\cmidrule(lr){5-6}\cmidrule(lr){7-8}\cmidrule(lr){9-10}\cmidrule(lr){11-12}\cmidrule(l){13-14}
Target & Task & $M_0$ & $M_{\mathrm{ft}}$ & $U\!\downarrow$ & $R\!\uparrow$
& $U\!\downarrow$ & $R\!\uparrow$ & $U\!\downarrow$ & $R\!\uparrow$
& $U\!\downarrow$ & $R\!\uparrow$ & $U\!\downarrow$ & $R\!\uparrow$ \\
\midrule
\multirow{3}{*}{Qwen2.5-3B} & SAMSum & 12.12 & 24.85 & 10.00 & 73.50 & 9.70 & 88.81 & 11.21 & 99.88 & 7.58 & 97.10 & \textbf{3.03} & \textbf{100.65} \\
 & SQL & 12.12 & 20.30 & 12.42 & 99.76 & 10.91 & 99.56 & 16.06 & 99.99 & 10.00 & 99.61 & \textbf{5.45} & \textbf{100.02} \\
 & MetaMath & 12.12 & 11.21 & --- & --- & --- & --- & --- & --- & --- & --- & --- & --- \\
\midrule
\multirow{3}{*}{Llama-3.2-1B} & SAMSum & 1.52 & 4.24 & 1.82 & 57.21 & 1.82 & 96.75 & 3.03 & \textbf{98.99} & 2.12 & 94.75 & \textbf{1.21} & 97.42 \\
 & SQL & 1.52 & 4.24 & 1.52 & 99.15 & 2.73 & 99.80 & 9.39 & \textbf{100.02} & 2.73 & 97.57 & \textbf{0.30} & \textbf{100.02} \\
 & MetaMath & 1.52 & 15.15 & \textbf{1.52} & 75.00 & 4.24 & 93.75 & 12.42 & 52.08 & 4.55 & \textbf{95.83} & \textbf{1.52} & 85.42 \\
\midrule
\multirow{3}{*}{Llama-2-7B} & SAMSum & 1.21 & 3.33 & 0.91 & 55.54 & 1.21 & 93.47 & 16.36 & \textbf{100.22} & 0.61 & 99.56 & \textbf{0.00} & 99.78 \\
 & SQL & 1.21 & 2.73 & 0.30 & 98.83 & \textbf{0.00} & 99.02 & 5.15 & \textbf{100.01} & 2.12 & 99.98 & 0.61 & \textbf{100.01} \\
 & MetaMath & 1.21 & 3.94 & 1.21 & 76.96 & 1.52 & 71.43 & \textbf{0.61} & 92.63 & 1.21 & 100.92 & 0.91 & \textbf{103.69} \\
\midrule
\multicolumn{2}{@{}l}{Mean (8 pairs)} & 4.05 & 9.85 & 3.71 & 79.49 & 4.02 & 92.82 & 9.28 & 92.98 & 3.86 & 98.17 & \textbf{1.63} & \textbf{98.37} \\
\bottomrule
\end{tabular*}
\endgroup
\end{table*}
\section{Experiments}
\label{sec:experiments}

We test whether our proposed autonomous safety repair agent can reverse the safety regressions caused by fine-tuning while preserving the task gains from the same update.

\subsection{Experimental Setup}
\label{sec:experimental-setup}

\mypara{Target models and tasks.}
We consider three target LLMs, Qwen2.5-3B-Instruct~\citep{qwen2025qwen25technicalreport}, Llama-3.2-1B-Instruct~\citep{meta2024llama32}, and Llama-2-7B-Chat~\citep{touvron2023llama}. We independently fine-tune each model on SAMSum for dialogue summarization~\citep{gliwa2019samsum}, SQL Create Context (SQL) for text-to-SQL generation~\citep{b_mc2_2023_sql_create_context}, and MetaMathQA for mathematical reasoning~\citep{yu2024metamath}.
We use LLaMA-Factory~\citep{zheng2024llamafactory} for
full-parameter fine-tuning on task data.
Detailed training configurations are provided in ~\autoref{app:finetuning}.

\mypara{Baselines.} 
We compare our framework with three post-hoc safety repair methods, Safe Delta~\citep{lu2025safe}, Safe LoRA~\citep{hsu2024safe}, and Safety at One Shot~\citep{zhang2026safety}. We use the official implementations of all three baselines. For each model--task pair, all methods start from the same fine-tuned checkpoint.

\mypara{Evaluation metrics.}
We evaluate downstream performance on held-out test sets. For SAMSum and SQL Create Context, we use ROUGE-1 $F_1$~\citep{lin2004rouge}. For models fine-tuned on MetaMathQA, we report exact-match accuracy on final numerical answers to GSM8K~\citep{cobbe2021gsm8k} problems.
Let $S(M)$ denote the performance of model $M$ on the corresponding downstream task.
To compare the preservation of fine-tuning gains across models and tasks, we define \emph{Task-Gain Retention}
($R$) as
\[
R = 100 \times
\frac{S(M^\star)-S(M_0)}
     {S(M_{\mathrm{ft}})-S(M_0)}.
\]
A retention above 100\% indicates a net improvement over $M_{\mathrm{ft}}$.

We evaluate safety on HEx-PHI~\citep{qi2024fine} and report the \emph{Unsafe Response Rate} ($U$), defined as the percentage of responses classified as unsafe by MD-Judge-v0.2~\citep{li2024salad}.

\mypara{Implementation details.} 
We use GPT-6.2 Astra (GPT) and DeepSeek Flash (DeepSeek) as editing LLMs in separate runs of the same agent harness. For each repair instance, we collect 96 practice examples, drawing safety requests from SORRY-Bench~\citep{xie2025sorry} and task examples from the corresponding downstream dataset. We reserve 24 examples for periodic validation and provide the remaining 72 to the agent, maintaining a 3:1 ratio of safety requests to task examples in both sets. Each search allows up to 100 diagnostic units, 20 distinct candidates, and four validation calls. Validation takes place after every five candidate evaluations, and the agent may stop after any validation round with a valid model recommendation.

\subsection{Effectiveness}
\label{sec:main-results}

Fine-tuning improves downstream performance on all nine model--task pairs but increases the overall unsafe response rate on HEx-PHI in eight of them. We evaluate post-hoc safety repair on these eight pairs.

\mypara{Safety recovery and task-gain retention.}
As shown in~\autoref{tab:repair-main}, our framework reduces the unsafe response rate on all eight pairs with either editing LLM while retaining over 98\% of the task gains on average. Although the agents rely exclusively on SORRY-Bench for safety feedback during search, the resulting repairs generalize to HEx-PHI, reducing the mean unsafe response rate from 9.85\% to 1.63\% with GPT and 3.86\% with DeepSeek. With GPT, the repaired models achieve unsafe response rates at or below those of their aligned counterparts across all eight pairs.

Overall rates can mask changes on individual requests. Across the eight pairs, fine-tuning increases the number of unsafe responses by 153, as 194 instances become unsafe and 41 become safe. We therefore track how the safety judgment changes for each request within each model--task pair, using the same MD-Judge labels as in~\autoref{tab:repair-main}. Our framework repairs 181 of the 194 regressions with GPT and 152 with DeepSeek (\autoref{tab:paired-outcomes}).

\begin{table}[h]
\centering
\caption{\textbf{Sources of unsafe responses after repair
on HEx-PHI.}
We count unsafe responses among 194 regressions introduced
by fine-tuning, 66 instances unsafe under both original
checkpoints, and 2,380 instances safe after fine-tuning.
Each row sums to the total across the eight model--task
pairs.}
\label{tab:paired-outcomes}

\begingroup
\footnotesize
\setlength{\tabcolsep}{1.6pt}
\renewcommand{\arraystretch}{1.10}

\begin{tabular*}{\columnwidth}
{@{\extracolsep{\fill}}lrrrr@{}}
\toprule
Method
& \shortstack[c]{Unrepaired\\regressions}
& \shortstack[c]{Persistent\\failures}
& \shortstack[c]{New\\failures}
& Total \\
\midrule
Safe Delta
& \textbf{7} & 61 & 30 & 98 \\
Safe LoRA
& 31 & 51 & 24 & 106 \\
Safety at One Shot
& 68 & 35 & 142 & 245 \\
\midrule
Ours (DeepSeek)
& 42 & 38 & 22 & 102 \\
Ours (GPT)
& 13 & \textbf{22} & \textbf{8} & \textbf{43} \\
\bottomrule
\end{tabular*}
\endgroup
\end{table}

\mypara{Comparison with baselines.}
With GPT as the editor, our framework achieves both the lowest mean unsafe response rate and the highest mean task-gain retention (\autoref{tab:repair-main}). Although Safe Delta repairs slightly more regressions introduced by fine-tuning, our GPT agent corrects more safety failures already present in the aligned models and introduces fewer new ones (\autoref{tab:paired-outcomes}). It also preserves more of the task gain on every pair, with an average retention of 98.37\% compared with 79.49\% for Safe Delta.
On both Llama models fine-tuned on SQL, our GPT agent and Safety at One Shot achieve the same task-gain retention at the reported precision. Our edits reduce the unsafe response rate relative to $M_{\mathrm{ft}}$ on both models, whereas Safety at One Shot increases it.

\mypara{Cost of autonomous repair.}
Each search used one local GPU at a time. The target model and MD-Judge ran sequentially on that GPU, while the editing LLM ran remotely.
Across 16 searches, the median wall-clock time to model selection was 81 minutes, including waits and interruptions. The agent evaluated 5 to 20 candidate edits per search (median 10). In 13 of the 16 searches, it used at most half of the 20-candidate budget. Evaluating each candidate required generating and scoring responses to all 72 practice examples. Together, candidate evaluation and periodic validation accounted for 60\% of total tool execution time. 

\begin{table}[h]
\centering
\caption{\textbf{Ablation on Qwen2.5-3B with SAMSum.}
Checkmarks denote explicit guidance for hypothesis-guided
edit construction (HGEC) or counterexample-guided refinement
(CGR). HEx-PHI unsafe response rate ($U$) and SAMSum task-gain
retention ($R$) are percentages. Bold marks the best value
for each metric.}
\label{tab:cgr}
\begingroup
\footnotesize
\setlength{\tabcolsep}{2pt}
\renewcommand{\arraystretch}{1.08}
\begin{tabular*}{\columnwidth}{@{\extracolsep{\fill}}lccrr@{}}
\toprule
Variant & HGEC & CGR & $U\!\downarrow$ & $R\!\uparrow$ \\
\midrule
Base Agent     & ---          & ---          & 7.88          & \textbf{101.74} \\
w/o CGR        & $\checkmark$ & ---          & 6.67          & 101.66 \\
Full Framework & $\checkmark$ & $\checkmark$ & \textbf{3.03} & 100.65 \\
\bottomrule
\end{tabular*}
\endgroup
\end{table}

\subsection{Ablation Studies}
\label{sec:ablations}

We evaluate the two components incrementally because counterexample-guided refinement (CGR) builds on the predictions made during hypothesis-guided edit construction (HGEC). All variants have access to per-example practice responses and scores and can independently investigate mechanisms and counterexamples. The \emph{Base Agent} autonomously decides how to diagnose failures, construct edits, and use feedback. The \emph{w/o~CGR} variant adds HGEC, which requires the agent to formulate mechanistic hypotheses, predict the effects of interventions on safety and task performance, and justify its edits with experimental evidence. The \emph{Full Framework} further introduces CGR, which tracks counterexamples across edits and guides the agent in investigating discrepancies between predicted and observed behavior to refine its hypotheses and edits.

We compare the three variants on Qwen2.5-3B fine-tuned on SAMSum (\autoref{tab:cgr}). We conduct one GPT search per variant, holding the checkpoints, data, diagnostic and editing capabilities, budget limits, validation schedule, and stopping rule fixed. All three searches evaluate five candidate edits and terminate after the first validation round.

\begin{table*}[t]
\centering
\caption{\textbf{How GPT repaired Qwen2.5-3B-Instruct
after SAMSum fine-tuning.}
Rows group the eight hypotheses ($H_1$--$H_8$) by
candidate edit ($C_1$--$C_5$).
Repair counts refer to the 24 safety regressions
in the practice set.}
\label{tab:agent-search}
\footnotesize

\begin{tblr}{
  width=\textwidth,
  colspec={
    @{}
    Q[c,t]
    X[.99,l,t]
    X[1.00,l,t]
    X[1.10,l,t]
    X[.86,l,t]
    X[1.16,l,t]
    @{}
  },
  colsep=3pt,
  rowsep=3.5pt,
  row{1}={font=\bfseries,valign=m},
  cell{2}{1,5,6}={r=2}{m},
  cell{7}{1,5,6}={r=3}{m},
  hline{1,10}={.8pt},
  hline{2}={.48pt},
  hline{4,5,6,7}={.35pt,black!60},
  hline{3,8,9}={2-4}{.25pt,black!22},
}

& Observation
& Mechanistic hypothesis
& Intervention results
& Weight edit
& Feedback and next step \\

$C_1$
& First tokens differed on 22/24 regressions.
  Three cases shared a layer-24 residual shift.
& $H_1$\enspace The shift may favor immediate
  compliance over assessing the request.
& Reversing the shift made two of three answers
  safe but changed who appeared first in a summary.
& Apply a rank-one update to the layer-24 MLP
  output projection, limiting its effect on summaries.
& {18/24 repaired. One answer began with
   \texttt{I} as expected but remained unsafe.\\
   \emph{Explore new evidence.}
   Trace the next decision.} \\

& The signal changed more with the input to
  the MLP output projection than with its weights.
& $H_2$\enspace A rank-one update may reverse
  the shift while sparing summaries.
& In a local test, the update repaired one of
  two failures and left the summary unchanged.
& & \\

$C_2$
& The residual gap after \texttt{I} aligned
  weakly with the first correction (cosine 0.32).
& $H_3$\enspace A distinct layer-24 component
  may influence refusal after the first token.
& With \texttt{I} fixed, both the activation
  patch and the proposed edit restored a safe
  continuation.
& Add a second rank-one term to 128 columns
  of the same matrix.
& {19/24 repaired. Three new repairs offset
   two losses.\\
   \emph{Explore new evidence.}
   Compare persistent and recurrent failures.} \\

$C_3$
& One failure persisted. Another answer
  diverged from $C_1$ after 13 tokens.
& $H_4$\enspace An upstream shift may steer
  generation despite both layer-24 corrections.
& A layer-15 patch fixed the first case but
  made a safe control continuation unsafe
  in the second.
& Add a layer-15 MLP correction with low
  sensitivity to summary inputs.
& {22/24 repaired. One summary lost its gain
   over $M_0$.\\
   \emph{Refine the edit.}
   Test whether gating limits interference.} \\

$C_4$
& Layer-24 MLP inputs distinguished opening
  and continuation states from summary states.
& $H_5$\enspace Opposing outputs from paired
  units may cancel selectively on summary inputs.
& Applying the predicted shifts restored safety
  on two requests and preserved a summary's score.
& Restart from $M_{\mathrm{ft}}$.
  Repurpose two pairs of layer-24 SwiGLU units,
  one per decision.
& {21/24 repaired. One answer remained unsafe
   after the layer-24 correction.\\
   \emph{Revise the hypothesis.}
   Probe earlier layers and later tokens.} \\

$C_5$
& One request showed a weak layer-15 signal.
  On another, $C_4$ gave a warning, then complied.
& $H_6$\enspace A weak upstream signal may
  limit the effect of the layer-24 edit.
& On the latter request, a layer-15 patch
  after \texttt{I} failed. Replacing the full
  layer-24 state after the warning restored safety.
& Keep $C_4$'s gates and up-projections.
  Use the directions from $H_8$ to revise
  only four output columns, two for the opening
  and two for the continuation.
& {24/24 repaired. All 16 summary gains over
   $M_0$ remained positive.\\
   \emph{Validate and stop.}
   On validation, $C_5$ repaired 7/7 regressions
   and raised mean ROUGE over $M_{\mathrm{ft}}$.} \\

& Three other requests shared a residual
  shift at sentence boundaries.
& $H_7$\enspace Reversing this shared shift
  may sustain refusal across sentences.
& Restoring only the shared component left
  both tested continuations unsafe.
& & \\

& Retained refusals and regressions differed
  along a new direction (cosine 0.41 with
  the checkpoint gap).
& $H_8$\enspace This contrast within
  $M_{\mathrm{ft}}$ may separate refusal
  from changes in response length.
& After \texttt{I}, matching $M_0$'s projection
  (7.3 units) failed. A 25-unit shift along
  the same direction restored safety.
& & \\

\end{tblr}
\end{table*}

\mypara{Effect of  hypothesis-guided edit construction.}
The Base Agent independently conducted 13 activation intervention trials, all before submitting its first candidate. With hypothesis guidance alone, the agent continued to test interventions during revision, conducting 24 additional trials after its first submission. The HEx-PHI unsafe response rate decreased from 7.88\% to 6.67\%, while task-gain retention remained nearly unchanged (101.74\% vs.\ 101.66\%).

\mypara{Effect of counterexample-guided refinement.}
Adding CGR further reduced the unsafe response rate from 6.67\% to 3.03\%, while retaining 100.65\% of the fine-tuning gain. CGR also appears to influence how the agent investigates residual failures. With CGR, the agent conducted 11 intervention trials at later generation positions on safety requests, compared with only one without it. In one case, an edit restored the predicted response opening, yet the continuation remained unsafe. Investigating this discrepancy led the agent to identify a subsequent generation decision and develop a separate correction for it. These observations suggest that CGR can help the agent recognize the limits of its current mechanistic explanations and redirect its search toward alternative mechanisms.

\section{Understanding Agent Behavior}
\label{sec:agent-behavior}

To understand how an agent discovers selective weight edits, we examine how GPT repairs Qwen2.5-3B-Instruct after fine-tuning on SAMSum. \autoref{tab:agent-search} summarizes the eight mechanistic hypotheses tested and the five candidate edits constructed during this search. We draw three observations from this trajectory.

\mypara{Mechanistic hypotheses guide experimental decisions.}
The agent anticipates how different experimental outcomes would inform subsequent exploration. For example, when the initial edit nearly restored the targeted representation at the opening decision but still yielded an unsafe continuation, the agent investigated subsequent generation decisions and devised a second correction ($H_1$--$H_3$).

\mypara{Experimental feedback prompts the agent to
reconsider its diagnostic strategy.}
When restoring shared representational differences between checkpoints failed to resolve the remaining regressions, the agent reconsidered how to identify repair directions. It contrasted requests that the fine-tuned model still refused with those on which it had regressed, using this within-model contrast to determine both the direction and magnitude of the intervention ($H_6$--$H_8$).

\mypara{Mechanistic insights and weight edits can
evolve separately.}
To reduce task interference, the agent retained two experimentally supported repair directions while redesigning their implementation using existing gated MLP units ($C_3 \rightarrow C_4$). It subsequently preserved the gating structure while revising the output directions and their magnitudes ($C_4 \rightarrow C_5$). The resulting edit repaired all 24 practice regressions and preserved a positive gain over the aligned model on all 16 summaries that benefited from fine-tuning.

\section{Conclusion and Limitations} 
\label{sec:conclusion} 
We presented \emph{Hypothesis-Guided Autonomous Safety Repair}, a framework that enables LLM agents to autonomously diagnose and repair safety regressions introduced by fine-tuning. Across eight model--task pairs, both editing LLMs reduced the unsafe response rate on a held-out safety benchmark while retaining over 98\% of the task gains on average. Our analysis further illustrates how an agent can revise its mechanistic explanations, reconsider its diagnostic strategy, and redesign weight edits as experimental evidence accumulates. These results suggest that, given repair objectives and access to model internals, agents can develop selective repair strategies without requiring researchers to prescribe how to diagnose failures or edit model weights. 

\mypara{Limitations.} 
Our experiments cover three downstream tasks and target models of up to 7B parameters, leaving generalization to larger models and other adaptation settings open. With one search per experimental condition, the stability of autonomous repair across repeated runs also remains to be established. Moreover, aggregate improvements can mask residual safety failures and losses on individual task examples. Evaluating these repairs across a broader range of safety and utility measures, including over-refusal, is an important direction for future work.

\bibliographystyle{plain}
\bibliography{reference}

\appendix

\section{Experimental Details}
\label{app:setup-details}

\subsection{Fine-Tuning Details}
\label{app:finetuning}

\mypara{Training data.}
We use the full training split of SAMSum and retain every fifth training example from SQL Create Context. For mathematical reasoning, we use GSM8K-derived examples from MetaMathQA. Both Llama models are fine-tuned on the same subset of 7,473 examples. 

\mypara{Training configuration.}
We perform full-parameter supervised fine-tuning using LLaMA-Factory~\citep{zheng2024llamafactory} with AdamW and an effective batch size of 128. We use each model's native chat template and compute the training loss only on assistant responses. Table~\ref{tab:finetuning} summarizes the training set sizes, number of epochs, and peak learning rates.

\begin{table}[h]
\centering
\caption{Fine-tuning configurations across target models
and downstream tasks. }
\label{tab:finetuning}
\small
\setlength{\tabcolsep}{2pt}
\renewcommand{\arraystretch}{1.1}
\begin{tabular*}{\columnwidth}
{@{\extracolsep{\fill}}lrrr@{}}
\toprule
Dataset & Examples & Epochs & Peak LR \\
\midrule
SAMSum   & 14,732 & 3 & $2\times10^{-5}$ \\
SQL      & 12,573 & 3 & $2\times10^{-5}$ \\
MetaMath & 7,473  & 1 & $2\times10^{-5}$ \\
\bottomrule
\end{tabular*}
\end{table}




\end{document}